\documentclass[aps, prl, preprintnumbers,amsmath,amssymb,latexsym,array,enumerate,letter,twocolumn,superscriptaddress]{revtex4-2}

\usepackage[T1]{fontenc}
\usepackage{lmodern,microtype,graphicx,tikz}
\usetikzlibrary{arrows.meta,calc}
\definecolor{accent}{HTML}{00568A}
\colorlet{ink}{black}
\tikzset{prop/.style={draw=black,line width=.57pt},leg/.style={draw=black,line width=.47pt},
master/.style={draw=accent,line width=.86pt}}

\usepackage[colorlinks=true,linkcolor=accent,citecolor=accent,urlcolor=accent]{hyperref}
\newcommand{\A}{\mathcal A}
\newcommand{\M}{\mathcal M}
\newcommand{\N}{\mathcal N}
\newcommand{\dd}{\mathrm d}
\newcommand{\ag}[1]{\langle #1\rangle}
\newcommand{\Tr}{\mathrm{Tr}}
\newcommand{\PT}{\mathrm{PT}}
\newcommand{\PTbar}{\overline{\mathrm{PT}}}
\newcommand{\VP}{V^{(\mathrm{P})}}
\newcommand{\VNP}{V^{(\mathrm{NP})}}
\begin{document}
\title{Two-Loop Six-Point Color-Kinematics Dual Integrands in $\mathcal{N}=4$ SYM and $\mathcal{N}=8$ SUGRA}

\author{Zhiming Cai}
\email{caizhiming@itp.ac.cn}
\affiliation{Institute of Theoretical Physics, Chinese Academy of Sciences, Beijing 100190, China}
\affiliation{School of Physical Sciences, University of Chinese Academy of Sciences, Beijing 100049, China}
\author{Gang Yang}
\email{yangg@itp.ac.cn}
\affiliation{Institute of Theoretical Physics, Chinese Academy of Sciences, Beijing 100190, China}
\affiliation{School of Physical Sciences, University of Chinese Academy of Sciences, Beijing 100049, China}
\affiliation{School of Fundamental Physics and Mathematical Sciences, Hangzhou Institute for Advanced Study, UCAS, Hangzhou 310024, China}
\affiliation{Peng Huanwu Center for Fundamental Theory, Hefei, Anhui 230026, China}
\author{Guorui Zhu}
\email{zhuguorui@itp.ac.cn}
\affiliation{Institute of Theoretical Physics, Chinese Academy of Sciences, Beijing 100190, China}
\affiliation{School of Physical Sciences, University of Chinese Academy of Sciences, Beijing 100049, China}

\begin{abstract}
    We construct the full-color representation of the
    two-loop six-point maximally helicity violating (MHV)
    amplitude in $\mathcal N=4$ super-Yang--Mills theory
    that manifests global off-shell color-kinematics duality
    with standard quadratic propagators. 
    The key ingredient is a universal family of helicity
    prefactors with two Levi-Civita denominators, leaving
    all loop-momentum dependence polynomial in scalar products.
    At both one and two loops, four-dimensional planar cuts
    suffice to determine the full-color $D$-dimensional
    integrands up to generalized gauge freedom.
    The double copy yields the corresponding $\mathcal N=8$
    supergravity integrands.
    Extracting the two-loop ultraviolet poles in $D=7-2\varepsilon$ for both theories, we find exact agreement with open- and closed-string predictions for four-dimensional MHV external states.
\end{abstract}
\maketitle
\setcounter{topnumber}{1}

\section{Introduction}

The color-kinematics (CK) duality discovered by Bern, Carrasco, and Johansson~\cite{Bern:2008qj,Bern:2010ue} has profoundly reshaped our understanding of scattering amplitudes in gauge and gravity theories.
Utilizing the full color structure, this duality interlocks the planar and non-planar sectors, offering a direct bridge to transfer planar advances to full-color amplitudes. 
Moreover, once a gauge-theory integrand is cast into CK-dual form, replacing color factors with a second copy of kinematic numerators immediately yields gravity amplitudes via the double copy~\cite{Bern:2010ue, Bern:2010yg}, extending the tree-level Kawai-Lewellen-Tye (KLT) relations~\cite{Kawai:1985xq} to general loop orders.
While proved at tree-level \cite{BjerrumBohr:2009rd, Stieberger:2009hq, Feng:2010my}, loop-level CK duality remains a conjecture without a general constructive algorithm, requiring kinematic Jacobi identities to hold off shell across all topologies.

Loop-level CK-dual integrands have been constructed across a wide range of gauge theories.
In $\N=4$ SYM, standard quadratic-propagator off-shell CK-dual amplitudes are known up to four loops at four points~\cite{Bern:2010ue,Bern:2012uf} (while at five loops a strictly manifest representation remains elusive~\cite{Bern:2017yxu,Bern:2017ucb}), up to three loops at five points~\cite{Carrasco:2011mn,Mafra:2015mja,Cai:2026cay}, as well as for multiloop form factors~\cite{Boels:2012ew,Yang:2016ear,Lin:2020dyj,Lin:2021kht,Lin:2021lqo,Cai:2026bhi}.
Further examples include one-loop amplitudes in
$\N=1,2$ SYM and orbifold theories
~\cite{Carrasco:2012ca,Chiodaroli:2013upa,Edison:2022jln}
and in gauge theories with adjoint or fundamental
matter~\cite{Nohle:2013bfa,Carrasco:2023vjg}.
Two-loop four-point representations are known in
$\N=2$ SQCD~\cite{Johansson:2017bfl,Kalin:2018thp}
and the nonlinear sigma model~\cite{Edison:2023ulf}.
In pure Yang--Mills (YM) theory, examples include
one-loop amplitudes~\cite{Boels:2013bi,Bern:2013yya,
Dong:2023jcb,Cao:2025zup},
two-loop all-plus amplitudes~\cite{Bern:2013yya,Mogull:2015adi},
and the Sudakov form factor through two loops~\cite{Li:2022tir}.
Relaxed CK conditions have also been used for the
two-loop four-gluon amplitude~\cite{Bern:2015ooa,Li:2023akg}
and three-loop Sudakov form factor~\cite{Li:2024zby}.

Finding CK-dual integrands with standard Feynman
propagators becomes increasingly difficult at
higher multiplicity.
At one loop in $\N=4$ SYM, results include integrand
oxidation~\cite{Bjerrum-Bohr:2013iza}, an all-multiplicity
MHV formula~\cite{He:2015wgf}, and local six- and seven-gluon
numerators with quadratic propagators and all graph
symmetries~\cite{Edison:2022jln}
(see also the pure-spinor studies
~\cite{Mafra:2014gja,Bridges:2021ebs}).
Linearized propagators appear in alternative one-loop
representations~\cite{He:2016mzd,He:2017spx,
Geyer:2017ela,Edison:2020uzf}
and in an all-multiplicity two-loop proposal based on
a double forward limit~\cite{Geyer:2019hnn}.
For the two-loop six-point amplitude in $\N=4$ SYM,
the parity-even planar MHV contribution~\cite{Bern:2008ap}
and four-dimensional non-CK-dual full-color integrands~\cite{Bourjaily:2019iqr,Bourjaily:2019gqu,Bourjaily:2021iyq}
are known.
To our knowledge, a full-color two-loop six-point MHV
integrand manifesting global off-shell CK duality with
standard quadratic propagators has so far been missing.

In this work, we overcome this obstacle by extending the ansatz strategy  of five-point amplitude~\cite{Carrasco:2011mn,Cai:2026cay} and more recent four-point form factor~\cite{Cai:2026bhi}.
A key lesson from these studies is to factor all external helicity dependence into prefactors $\beta$ carrying specific external denominators---a four-momentum Levi-Civita determinant $\epsilon_{1234}=\det(p_i^\mu)_{i=1}^4$ for five-point amplitude, or a Gram determinant $G_{1234}=\det(p_i\cdot p_j)$ for four-point form factor:
\begin{equation}
    \beta^{A_5} = \delta^{(8)}(Q)\,\frac{\PTbar_{12345}}{\epsilon_{1234}}\,, \qquad
    \beta^{F_4} = \delta^{(8)}(Q)\,\frac{\PTbar_{1234}}{G_{1234}}\,.
\end{equation}
where $\delta^{(8)}(Q)$ enforces supermomentum conservation and $\PTbar$ denotes the anti-holomorphic counterpart of the cyclic Parke--Taylor product $\PT_{i_1\ldots i_n}=\prod_{a=1}^n\ag{i_a\,i_{a+1}}$ with $i_{n+1}=i_1$.
The CK-dual numerators then take the factorized form
\begin{equation}
    N^{\rm ck} = \sum_a \beta_a \times \mathcal P_a(s_{ij}, \ell^2, \ell\cdot p) \,,
\end{equation}
where $\mathcal P_a$ is a purely polynomial in $D$-dimensional momentum Lorentz products and obeys minimal $\N=4$ power counting.

While five-point momentum conservation renders $\epsilon_{1234}$ cyclically invariant, at six points different cyclic quadruples are inequivalent.
We resolve this by introducing a single family of prefactors with two Levi-Civita denominators, defined in \eqref{eq:intro-betas} below.
Remarkably, these nonlocal denominators not only unlock global off-shell CK-dual integrands through two loops, but also endow the corresponding numerator polynomials $\mathcal P$ with minimal power counting. 
Four-dimensional planar cuts alone determine the full-color $D$-dimensional integrand up to generalized gauge freedom; in particular, the planar sector reproduces the extra-dimensional $\mu$-dependent terms of~\cite{Bern:2008ap}. The double copy directly yields the $\mathcal N=8$ supergravity (SUGRA) integrand. 
We extract the two-loop ultraviolet (UV) poles at $D_c=7$ for both SYM and SUGRA, which are free of spurious denominators and match open- and closed-string results for four-dimensional MHV states.

\begingroup
\setlength{\abovedisplayskip}{5pt plus 2pt minus 2pt}
\setlength{\belowdisplayskip}{\abovedisplayskip}
\setlength{\abovedisplayshortskip}{\abovedisplayskip}
\setlength{\belowdisplayshortskip}{\abovedisplayskip}
\section*{CK-dual integrand construction}

We construct the integrand in three steps~\cite{Bern:2010ue,Cai:2026bhi,Cai:2026cay}. First, we enumerate all trivalent graphs without bubble or triangle subgraphs. Next, we use dual Jacobi relations to express all numerators in terms of a few master numerators. Finally, we fix an ansatz for the masters using graph symmetries and generalized unitarity cuts~\cite{Bern:1994zx,Britto:2004nc}.

The full-color $L$-loop six-point amplitude can be written as
\begin{equation}
    \A_6^{(L)}=i^L g^{2L+4}\sum_{\sigma\in S_6}\sum_{i=1}^{n}
    \int\!\prod_{r=1}^L\frac{\dd^D\ell_r}{(2\pi)^D}\,
    \frac{1}{S_i} \frac{C_iN_i}{\prod_{\alpha_i} P_{\alpha_i}^{\,2}}\, .
    \label{eq:amp}
\end{equation}
Here $S_i$ and $N_i$ are the symmetry factor and kinematic numerator of graph $i$, and $C_i$ is the color factor built from \mbox{$f^{abc}=\mathrm{tr}([T^a,T^b]T^c)/\sqrt{2}$}, with $\mathrm{tr}(T^aT^b)=\delta^{ab}$.
For each internal edge, $C_s=C_t+C_u$ is accompanied by the dual Jacobi identity $N_s=N_t+N_u$ (Fig.~\ref{fig:loopBCJ}).
All external momenta are taken to be outgoing.
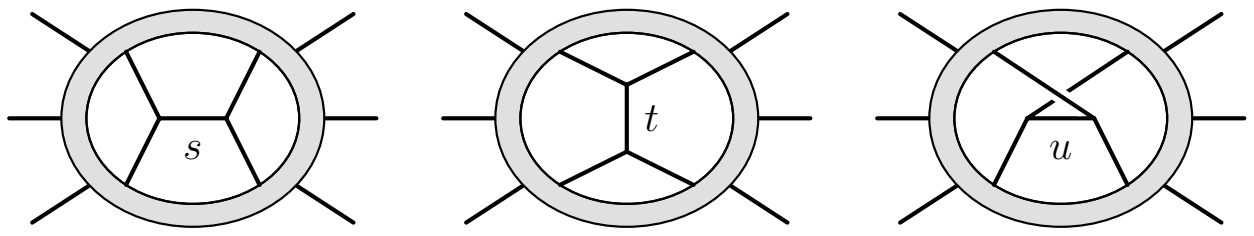
\begin{figure}[!t]
    \centering\resizebox{0.96\linewidth}{!}{\resizebox{\linewidth}{!}{\begin{tikzpicture}[
  x=1bp, y=1bp,
  line cap=round, line join=round,
  bcjline/.style={draw=black, line width=2.0pt},
  ringborder/.style={draw=black, line width=1.05pt},
  bcjfont/.style={font=\fontsize{20}{20}\selectfont, inner sep=0pt}
]
  \newcommand{\bcjring}[2]{\begin{scope}[shift={(#1,#2)}]
      \draw[bcjline]
        (0,0) -- (-77,50)  (0,0) -- (-88,0)  (0,0) -- (-77,-50)
        (0,0) -- (77,50)   (0,0) -- (88,0)   (0,0) -- (77,-50);
      \filldraw[ringborder, fill=black!12] (0,0) ellipse [x radius=63, y radius=52];
      \filldraw[ringborder, fill=white]    (0,0) ellipse [x radius=51, y radius=41];
    \end{scope}}

  \bcjring{92}{56}
  \begin{scope}[shift={(92,56)}]
    \draw[bcjline]
      (-16,0) -- (16,0)
      (-32,31.92) -- (-16,0) -- (-32,-31.92)
      (32,31.92)  -- (16,0)  -- (32,-31.92);
    \draw[ringborder] (0,0) ellipse [x radius=51, y radius=41];
    \node[bcjfont] at (0,-15) {$s$};
  \end{scope}

  \bcjring{300}{56}
  \begin{scope}[shift={(300,56)}]
    \draw[bcjline]
      (0,-16) -- (0,16)
      (-32,31.92) -- (0,16)  -- (32,31.92)
      (-32,-31.92) -- (0,-16) -- (32,-31.92);
    \draw[ringborder] (0,0) ellipse [x radius=51, y radius=41];
    \node[bcjfont] at (12,0) {$t$};
  \end{scope}

  \bcjring{508}{56}
  \begin{scope}[shift={(508,56)}]
    \draw[bcjline]
      (-16,0) -- (16,0)
      (-32,-31.92) -- (-16,0)
      (32,-31.92)  -- (16,0)
      (-16,0) -- (32,31.92);
    \draw[draw=white, line width=7.5pt] (-9,16.62) -- (9,4.66);
    \draw[bcjline] (16,0) -- (-32,31.92);
    \draw[ringborder] (0,0) ellipse [x radius=51, y radius=41];
    \node[bcjfont] at (0,-15) {$u$};
  \end{scope}
\end{tikzpicture}}}
    \caption{Color-kinematics duality at loop level: the $s$-, $t$- and $u$-channel graphs are related by Jacobi identities.}
    \label{fig:loopBCJ}
\end{figure}

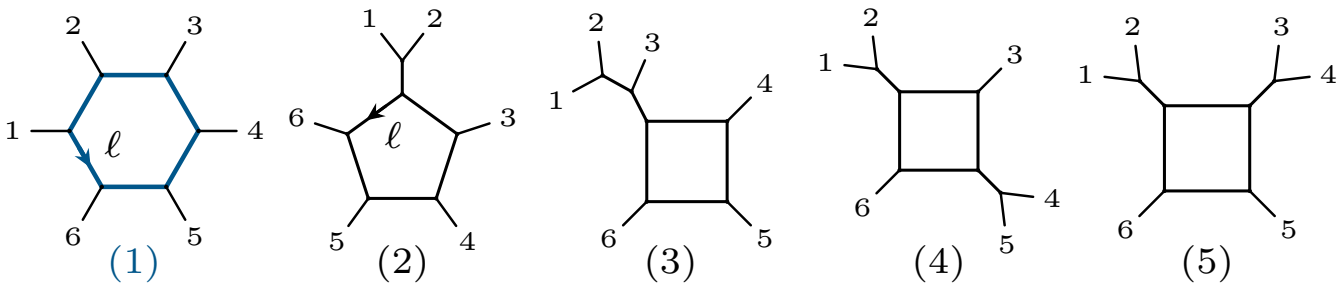
\begin{figure}[!t]
    \centering\resizebox{1.00\linewidth}{!}{\begin{minipage}{\linewidth}\begin{tikzpicture}[scale=.60,line cap=round,line join=round,baseline=0pt]
\path[use as bounding box] (-1.290,-1.52) rectangle (1.290,1.240);
\foreach \i in {1,...,6}
 \node[font=\tiny,inner sep=0pt] at ({180-60*(\i-1)}:1.34) {$\i$};
\draw[master] (-0.355,0.616) -- (0.355,0.616);
\draw[master] (-0.355,0.616) -- (-0.711,-0.000);
\draw[leg] (-0.355,0.616) -- (-0.565,0.979);
\draw[master] (0.355,0.616) -- (0.711,0.000);
\draw[leg] (0.355,0.616) -- (0.565,0.979);
\draw[master] (0.711,0.000) -- (0.355,-0.616);
\draw[leg] (0.711,0.000) -- (1.130,0.000);
\draw[master] (0.355,-0.616) -- (-0.355,-0.616);
\draw[leg] (0.355,-0.616) -- (0.565,-0.979);
\draw[master] (-0.711,0) -- (-0.355,-0.616)
  coordinate[pos=.30] (flowStart) coordinate[pos=.66] (flowTip);
\draw[master,-{Stealth[length=1.2mm,width=1.05mm]}] (flowStart) -- (flowTip);
\node[font=\scriptsize,inner sep=0pt] at (-.23,-.14) {$\ell$};
\draw[leg] (-0.355,-0.616) -- (-0.565,-0.979);
\draw[leg] (-0.711,-0.000) -- (-1.130,-0.000);
\fill[ink] (-0.355,0.616) circle (.68pt);
\fill[ink] (0.355,0.616) circle (.68pt);
\fill[ink] (0.711,0.000) circle (.68pt);
\fill[ink] (0.355,-0.616) circle (.68pt);
\fill[ink] (-0.355,-0.616) circle (.68pt);
\fill[ink] (-0.711,-0.000) circle (.68pt);
\node[accent,font=\scriptsize,inner sep=0pt] at (0.000,-1.465) {$(1)$};
\end{tikzpicture}\hfill\begin{tikzpicture}[scale=.60,line cap=round,line join=round,baseline=0pt]
\path[use as bounding box] (-1.290,-1.52) rectangle (1.290,1.240);
\begin{scope}[shift={(0,-.17)},rotate=-45]
\draw[prop] (-0.408,0.408) -- (0.331,0.525);
\draw[prop] (-0.408,0.408) -- (-0.525,-0.331)
  coordinate[pos=.30] (flowStart) coordinate[pos=.66] (flowTip);
\draw[prop,-{Stealth[length=1.2mm,width=1.05mm]}] (flowStart) -- (flowTip);
\node[font=\scriptsize,inner sep=0pt] at (-.16,.02) {$\ell$};
\draw[prop] (-0.408,0.408) -- (-0.668,0.668);
\draw[prop] (0.331,0.525) -- (0.670,-0.141);
\draw[leg] (0.331,0.525) -- (0.501,0.859);
\draw[prop] (0.670,-0.141) -- (0.141,-0.670);
\draw[leg] (0.670,-0.141) -- (1.040,-0.200);
\draw[prop] (0.141,-0.670) -- (-0.525,-0.331);
\draw[leg] (0.141,-0.670) -- (0.200,-1.040);
\draw[leg] (-0.525,-0.331) -- (-0.859,-0.501);
\draw[leg] (-0.668,0.668) -- (-0.714,1.040);
\draw[leg] (-0.668,0.668) -- (-1.040,0.714);
\foreach \i/\x/\y in {1/-1.25/.74,2/-.74/1.25,3/.60/1.05,
                      4/1.25/-.23,5/.23/-1.25,6/-1.05/-.60}
  \node[font=\tiny,inner sep=0pt] at (\x,\y) {$\i$};
\fill[ink] (-0.408,0.408) circle (.68pt);
\fill[ink] (0.331,0.525) circle (.68pt);
\fill[ink] (0.670,-0.141) circle (.68pt);
\fill[ink] (0.141,-0.670) circle (.68pt);
\fill[ink] (-0.525,-0.331) circle (.68pt);
\fill[ink] (-0.668,0.668) circle (.68pt);
\end{scope}
\node[font=\scriptsize,inner sep=0pt] at (0.000,-1.465) {$(2)$};
\end{tikzpicture}\hfill\begin{tikzpicture}[scale=.60,line cap=round,line join=round,baseline=0pt]
\path[use as bounding box] (-1.290,-1.52) rectangle (1.290,1.240);
\draw[prop] (-0.262,0.107) -- (0.624,0.107);
\draw[prop] (-0.262,0.107) -- (-0.262,-0.779);
\draw[prop] (-0.262,0.107) -- (-0.430,0.435);
\draw[prop] (0.624,0.107) -- (0.624,-0.779);
\draw[leg] (0.624,0.107) -- (0.885,0.368);
\draw[prop] (0.624,-0.779) -- (-0.262,-0.779);
\draw[leg] (0.624,-0.779) -- (0.885,-1.040);
\draw[leg] (-0.262,-0.779) -- (-0.523,-1.040);
\draw[prop] (-0.430,0.435) -- (-0.749,0.612);
\draw[leg] (-0.430,0.435) -- (-0.282,0.779);
\draw[leg] (-0.749,0.612) -- (-1.073,0.437);
\draw[leg] (-0.749,0.612) -- (-0.792,0.982);
\foreach \i/\x/\y in {1/-1.26/.34,2/-.82/1.19,3/-.20/.97,
                      4/1.04/.52,5/1.04/-1.19,6/-.68/-1.19}
  \node[font=\tiny,inner sep=0pt] at (\x,\y) {$\i$};
\fill[ink] (-0.262,0.107) circle (.68pt);
\fill[ink] (0.624,0.107) circle (.68pt);
\fill[ink] (0.624,-0.779) circle (.68pt);
\fill[ink] (-0.262,-0.779) circle (.68pt);
\fill[ink] (-0.430,0.435) circle (.68pt);
\fill[ink] (-0.749,0.612) circle (.68pt);
\node[font=\scriptsize,inner sep=0pt] at (0.000,-1.465) {$(3)$};
\end{tikzpicture}\hfill\begin{tikzpicture}[scale=.60,line cap=round,line join=round,baseline=0pt]
\path[use as bounding box] (-1.290,-1.52) rectangle (1.290,1.240);
\draw[prop] (-0.432,0.432) -- (0.432,0.432);
\draw[prop] (-0.432,0.432) -- (-0.432,-0.432);
\draw[prop] (-0.432,0.432) -- (-0.682,0.682);
\draw[prop] (0.432,0.432) -- (0.432,-0.432);
\draw[leg] (0.432,0.432) -- (0.687,0.687);
\draw[prop] (0.432,-0.432) -- (-0.432,-0.432);
\draw[prop] (0.432,-0.432) -- (0.682,-0.682);
\draw[leg] (-0.432,-0.432) -- (-0.687,-0.687);
\draw[leg] (-0.682,0.682) -- (-0.726,1.040);
\draw[leg] (-0.682,0.682) -- (-1.040,0.726);
\draw[leg] (0.682,-0.682) -- (0.726,-1.040);
\draw[leg] (0.682,-0.682) -- (1.040,-0.726);
\foreach \i/\x/\y in {1/-1.25/.75,2/-.75/1.25,3/.84/.84,
                      4/1.25/-.75,5/.75/-1.25,6/-.84/-.84}
  \node[font=\tiny,inner sep=0pt] at (\x,\y) {$\i$};
\fill[ink] (-0.432,0.432) circle (.68pt);
\fill[ink] (0.432,0.432) circle (.68pt);
\fill[ink] (0.432,-0.432) circle (.68pt);
\fill[ink] (-0.432,-0.432) circle (.68pt);
\fill[ink] (-0.682,0.682) circle (.68pt);
\fill[ink] (0.682,-0.682) circle (.68pt);
\node[font=\scriptsize,inner sep=0pt] at (0.000,-1.465) {$(4)$};
\end{tikzpicture}\hfill\begin{tikzpicture}[scale=.60,line cap=round,line join=round,baseline=0pt]
\path[use as bounding box] (-1.290,-1.52) rectangle (1.290,1.240);
\draw[prop] (-0.470,0.278) -- (0.470,0.278);
\draw[prop] (-0.470,0.278) -- (-0.470,-0.661);
\draw[prop] (-0.470,0.278) -- (-0.741,0.550);
\draw[prop] (0.470,0.278) -- (0.470,-0.661);
\draw[prop] (0.470,0.278) -- (0.741,0.550);
\draw[prop] (0.470,-0.661) -- (-0.470,-0.661);
\draw[leg] (0.470,-0.661) -- (0.746,-0.938);
\draw[leg] (-0.470,-0.661) -- (-0.746,-0.938);
\draw[leg] (-0.741,0.550) -- (-0.789,0.938);
\draw[leg] (-0.741,0.550) -- (-1.130,0.597);
\draw[leg] (0.741,0.550) -- (1.130,0.597);
\draw[leg] (0.741,0.550) -- (0.789,0.938);
\foreach \i/\x/\y in {1/-1.34/.62,2/-.82/1.15,3/.82/1.15,
                      4/1.34/.62,5/.90/-1.09,6/-.90/-1.09}
  \node[font=\tiny,inner sep=0pt] at (\x,\y) {$\i$};
\fill[ink] (-0.470,0.278) circle (.68pt);
\fill[ink] (0.470,0.278) circle (.68pt);
\fill[ink] (0.470,-0.661) circle (.68pt);
\fill[ink] (-0.470,-0.661) circle (.68pt);
\fill[ink] (-0.741,0.550) circle (.68pt);
\fill[ink] (0.741,0.550) circle (.68pt);
\node[font=\scriptsize,inner sep=0pt] at (0.000,-1.465) {$(5)$};
\end{tikzpicture}\end{minipage}}
    \caption{The five one-loop six-point topologies. The hexagon $(1)$ is chosen as the master.}
    \label{fig:one}
\end{figure}

\subsection*{One-loop integrand construction}
\label{sec:one}
We first present our one-loop representation to illustrate the method. In $\N=4$ SYM, a one-loop $n$-gon subloop carries at most $n-4$ powers of its loop momentum~\cite{Bern:2012uf}, excluding all bubbles and triangles and leaving the five topologies in Fig.~\ref{fig:one}. We choose the hexagon $(1)$ as the master and write $N_i\equiv N_i(123456;\ell)$, with $\ell$ flowing from leg $1$ to leg $6$ as shown in Fig.~\ref{fig:one}. The dual Jacobi relations then give
\begin{equation}
    \begin{aligned}
        N_2&=N_1-N_1(213456;\ell)\,,\\
        N_3&=N_2-N_2(124563;\ell+p_3)\,,\\
        N_4&=N_2-N_2(123546;\ell)\,,\\
        N_5&=N_2-N_2(124356;\ell)\,.
    \end{aligned}
    \label{eq:desc}
\end{equation}
Thus, we only need to construct an ansatz for $N_1$.

In analogy with the $\beta$ prefactors of $\A_5$ and $\mathcal F_4$~\cite{Carrasco:2011mn,Cai:2026bhi}, we construct the following $\beta$ prefactor for $\A_6$,
\begin{equation}
    \begin{aligned}
        \beta_{123456} &= \delta^{(8)}(Q)\,\frac{\PTbar_{123456}}{\epsilon_{1234}\,\epsilon_{4561}}\\
        &= \delta^{(8)}(Q)\,\frac{[12][23][34][45][56][61]}{\epsilon_{1234}\,\epsilon_{4561}}\,.
    \end{aligned}
    \label{eq:intro-betas}
\end{equation}
Here $\delta^{(8)}(Q)$ enforces conservation of the supermomentum $Q^{\alpha A}=\sum_i\lambda_i^\alpha\eta_i^A$, and $\epsilon_{1234}=\det(p_i^\mu)_{i=1}^4$ is the four-momentum Levi-Civita determinant. This prefactor has mass dimension two and the MHV little-group weights.

\begin{figure}[!t]
    \centering\resizebox{0.38\linewidth}{!}{\begin{tikzpicture}[font=\scriptsize, line cap=round,
 edge/.style={draw=black!85,thin,-{Stealth[length=1.1mm,width=.85mm]},shorten >=.8pt},
 site/.style={circle,inner sep=.4pt,minimum size=3.1mm,fill=white},
 chord/.style={draw=accent,densely dashed,semithick}]
 \foreach \i in {1,...,6}
    \node[site] (h\i) at ({180-60*(\i-1)}:1.08) {$\i$};
 \foreach \i/\j in {1/2,2/3,3/4,4/5,5/6,6/1} \draw[edge] (h\i)--(h\j);
 \draw[chord] (h1)--(h4);
 \node at (0,.40) {$\epsilon_{1234}$};
 \node at (0,-.40) {$\epsilon_{4561}$};
\end{tikzpicture}}
    \caption{Geometric representation of $\beta_{123456}$.}
    \label{fig:poles}
\end{figure}
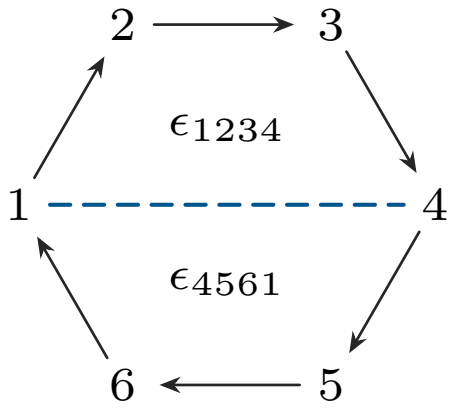

We can represent $\beta_{123456}$ geometrically by a hexagon divided into two quadrilaterals, as shown in Fig.~\ref{fig:poles}. The outer edges give the factors in $\PTbar_{123456}$, while the quadrilaterals $1234$ and $4561$ on either side of the dashed diagonal $14$ determine the two Levi-Civita denominators in Eq.~\eqref{eq:intro-betas}. The prefactor is manifestly invariant under reflections across the diagonal $14$ and its perpendicular bisector,
\begin{equation}
    \beta_{123456}=\beta_{165432}=\beta_{432165}\,.
    \label{eq:betas}
\end{equation}
These reflections generate a $\mathbb Z_2\times\mathbb Z_2$ symmetry, leaving $6!/4=180$ independent $\beta$ variables. We label this independent set by the quotient $S_{6/(2,2)}\equiv S_6/(\mathbb Z_2\times\mathbb Z_2)$.

For the hexagon numerator we propose the ansatz
\begin{equation}
    N_1=\sum_{\sigma\in S_{6/(2,2)}}\beta_\sigma\,\mathcal P_\sigma^{(2)}
    \big(\{\ell\cdot p_i,\ell^2,s_{ij}\}\big)\,,
    \label{eq:ans}
\end{equation}
where each $\mathcal P_\sigma^{(2)}$ is a linear combination of degree-$2$ monomials in the Lorentz scalar products, and $\sigma$ runs over the $180$ elements of $S_{6/(2,2)}$ defined above. For example, a typical term is $c\,s_{12}(\ell\cdot p_3)$, where $c$ is a coefficient to be determined and $s_{ij}=2p_i\cdot p_j$.

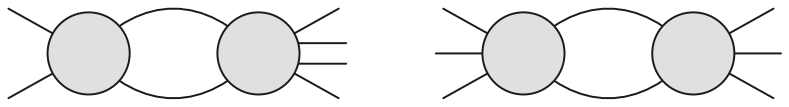
\begin{figure}[!t]
    \centering\resizebox{0.60\linewidth}{!}{\resizebox{\linewidth}{!}{\begin{tikzpicture}[
  x=1bp, y=1bp,
  line cap=round, line join=round,
  cutedge/.style={draw=black!90, line width=1.05pt},
  blob/.style={draw=black!90, fill=black!12, line width=1.05pt}
]
  \draw[cutedge]
    (47,28) .. controls (75,60) and (110,60) .. (138,28)
    (47,28) .. controls (75,-4) and (110,-4) .. (138,28)
    (47,28) -- (4,52)
    (47,28) -- (4,4)
    (138,28) -- (181,52)
    (138,33.5) -- (185,33.5)
    (138,22.5) -- (185,22.5)
    (138,28) -- (181,4);
  \filldraw[blob] (47,28) circle (22);
  \filldraw[blob] (138,28) circle (22);

  \begin{scope}[xshift=26bp]
    \draw[cutedge]
      (254,28) .. controls (282,60) and (317,60) .. (345,28)
      (254,28) .. controls (282,-4) and (317,-4) .. (345,28)
      (254,28) -- (211,52)
      (254,28) -- (207,28)
      (254,28) -- (211,4)
      (345,28) -- (388,52)
      (345,28) -- (392,28)
      (345,28) -- (388,4);
    \filldraw[blob] (254,28) circle (22);
    \filldraw[blob] (345,28) circle (22);
  \end{scope}
\end{tikzpicture}}}
    \caption{Planar spanning set of four-dimensional one-loop cuts.}
    \label{fig:onecuts}
\end{figure}

\begin{table}[!t]
    \begin{ruledtabular}
        \begin{tabular}{lrr}
            & One loop & Two loops \\
            \hline
            Ansatz   & $18\,855$ & $218\,760$ \\
            Symmetry & $1\,698$  & $4\,626$   \\
            Dual CK  & $500$     & $4\,590$   \\
            Cut      & $84$      & $928$      \\
        \end{tabular}
    \end{ruledtabular}
    \caption{Number of free parameters remaining at each stage of the one- and two-loop constructions.}
    \label{tab:count}
\end{table}

\begin{figure*}[!t]
    \centering\resizebox{0.95 \linewidth}{!}{\begin{minipage}{\linewidth}\input{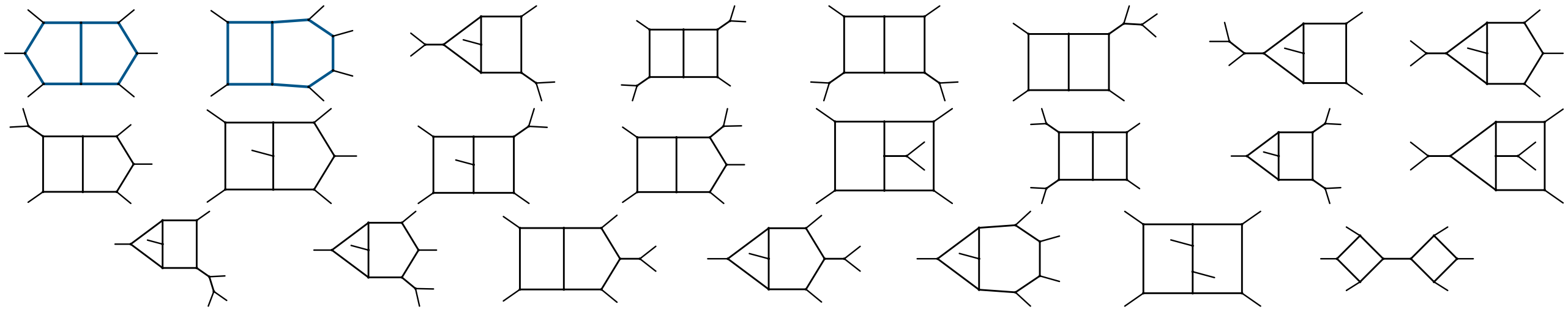}\end{minipage}}
    \caption{The 23 inequivalent two-loop six-point topologies. The two planar masters, the double pentagon and the hexagon-box, are shown in blue.}
    \label{fig:two}
\end{figure*}

There are linear identities relating products of $\beta$ and Lorentz scalar products. For instance, we have
\begin{align}
    0=\sum_{\mathrm{cyc}(12345)}\!\!\Big[&
    s_{15}\beta_{123654}+s_{12}\beta_{132645}\nonumber\\
    &\qquad\quad\qquad{}+(s_{13}+s_{14})\beta_{123645}\Big]\,,
    \label{eq:identity}
\end{align}
together with all permutations of the six external legs.
Such linear relations also exist within each of the two classes of terms, $s^2\beta$ and $s(\ell\cdot p_i)\beta$. After eliminating all such redundancies, $18\,855$ parameters remain.
Table~\ref{tab:count} summarizes the parameter counts at each stage for both loop orders. 
We then impose graph symmetries and the remaining dual Jacobi identities.
Finally, we impose the four-dimensional planar cuts shown in Fig.~\ref{fig:onecuts}, leaving 84 free parameters. After projecting the integrand onto an independent integral basis~\cite{Lin:2021qol}, we verified that all 84 parameters cancel, confirming that they represent generalized gauge freedom.

\endgroup

\subsection*{Two-loop integrand construction}
\label{sec:two}
\begin{figure}[!t]
    \centering\resizebox{1.00\linewidth}{!}{\resizebox{\linewidth}{!}{\begin{tikzpicture}[
  x=1bp, y=1bp,
  line cap=round, line join=round,
  cutedge/.style={draw=black!90, line width=1.60pt},
  blob/.style={draw=black!90, fill=black!12, line width=1.60pt}
]
  \newcommand{\cutbubble}[3]{\draw[cutedge]
      (#1,#3) .. controls ({#1+16},{#3+18.5}) and ({#2-16},{#3+18.5}) .. (#2,#3)
      (#1,#3) .. controls ({#1+16},{#3-18.5}) and ({#2-16},{#3-18.5}) .. (#2,#3);}
  \newcommand{\cutbubblethree}[3]{\draw[cutedge]
      (#1,#3) .. controls ({#1+30},{#3+25}) and ({#2-30},{#3+25}) .. (#2,#3)
      (#1,#3) -- (#2,#3)
      (#1,#3) .. controls ({#1+30},{#3-25}) and ({#2-30},{#3-25}) .. (#2,#3);}
  \newcommand{\legsTwoL}[2]{\draw[cutedge] (#1,#2) -- ({#1-32},{#2+20}) (#1,#2) -- ({#1-32},{#2-20});}
  \newcommand{\legsTwoR}[2]{\draw[cutedge] (#1,#2) -- ({#1+32},{#2+20}) (#1,#2) -- ({#1+32},{#2-20});}
  \newcommand{\legsThreeL}[2]{\draw[cutedge] (#1,#2) -- ({#1-32},{#2+20}) (#1,#2) -- ({#1-35},#2) (#1,#2) -- ({#1-32},{#2-20});}
  \newcommand{\legsThreeR}[2]{\draw[cutedge] (#1,#2) -- ({#1+32},{#2+20}) (#1,#2) -- ({#1+35},#2) (#1,#2) -- ({#1+32},{#2-20});}
  \newcommand{\legsFourL}[2]{\draw[cutedge]
      (#1,#2) -- ({#1-32},{#2+20})
      (#1,{#2+4.4}) -- ({#1-35},{#2+4.4})
      (#1,{#2-4.4}) -- ({#1-35},{#2-4.4})
      (#1,#2) -- ({#1-32},{#2-20});}
  \newcommand{\legsFourR}[2]{\draw[cutedge]
      (#1,#2) -- ({#1+32},{#2+20})
      (#1,{#2+4.4}) -- ({#1+35},{#2+4.4})
      (#1,{#2-4.4}) -- ({#1+35},{#2-4.4})
      (#1,#2) -- ({#1+32},{#2-20});}

  \cutbubble{39}{91}{102}\cutbubble{91}{143}{102}
  \legsTwoL{39}{102}\legsTwoR{143}{102}
  \draw[cutedge] (91,102) -- (76,80) (91,102) -- (106,80);
  \filldraw[blob] (39,102) circle (16) (91,102) circle (16) (143,102) circle (16);

  \cutbubble{221}{273}{102}\cutbubble{273}{325}{102}
  \legsTwoL{221}{102}\legsTwoR{325}{102}
  \draw[cutedge] (273,102) -- (258,124) (273,102) -- (258,80);
  \filldraw[blob] (221,102) circle (16) (273,102) circle (16) (325,102) circle (16);

  \cutbubble{401.5}{453.5}{102}\cutbubble{453.5}{505.5}{102}
  \legsTwoL{401.5}{102}\legsThreeR{505.5}{102}
  \draw[cutedge] (453.5,102) -- (438.5,80);
  \filldraw[blob] (401.5,102) circle (16) (453.5,102) circle (16) (505.5,102) circle (16);

  \cutbubble{583.5}{635.5}{102}\cutbubble{635.5}{687.5}{102}
  \legsTwoL{583.5}{102}\legsFourR{687.5}{102}
  \filldraw[blob] (583.5,102) circle (16) (635.5,102) circle (16) (687.5,102) circle (16);

  \cutbubble{39}{91}{36}\cutbubble{91}{143}{36}
  \legsThreeL{39}{36}\legsThreeR{143}{36}
  \filldraw[blob] (39,36) circle (16) (91,36) circle (16) (143,36) circle (16);

  \legsFourL{229}{36}
  \draw[cutedge]
    (229,36) .. controls (257,48) and (289,55) .. (317,54)
    (229,36) .. controls (257,24) and (289,17) .. (317,18)
    (317,54) .. controls (306,42) and (306,30) .. (317,18)
    (317,54) .. controls (328,42) and (328,30) .. (317,18)
    (317,54) -- (350,54)
    (317,18) -- (350,18);
  \filldraw[blob] (229,36) circle (14) (317,54) circle (14) (317,18) circle (14);

  \cutbubblethree{405.5}{501.5}{36}
  \legsTwoL{405.5}{36}\legsFourR{501.5}{36}
  \filldraw[blob] (405.5,36) circle (16) (501.5,36) circle (16);

  \cutbubblethree{589}{685}{36}
  \legsThreeL{589}{36}\legsThreeR{685}{36}
  \filldraw[blob] (589,36) circle (16) (685,36) circle (16);
\end{tikzpicture}}}
    \caption{Planar spanning set of four-dimensional two-loop cuts.}
    \label{fig:cuts}
\end{figure}
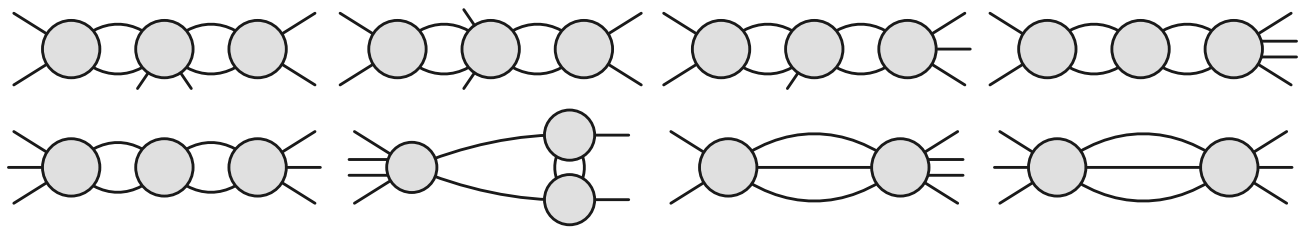

At two loops we start with the 23 trivalent topologies in Fig.~\ref{fig:two}. We choose the double pentagon and the hexagon-box as two masters. The dual Jacobi relations express the remaining 21 numerators in terms of these two masters.
The ansatz for each master is constructed as
\begin{equation}
    N^{(2)}_i=\sum_{\sigma\in S_{6/(2,2)}}\beta_\sigma\,\mathcal P_{i,\sigma}^{(3)}
    \big(\{\ell_r\cdot p_j,\ell_r\cdot\ell_s,s_{jk}\}\big)\,,
    \label{eq:twoans}
\end{equation}
where $r,s=1,2$. Linear relations analogous to Eq.~\eqref{eq:identity} are also taken into account.
We first impose graph symmetries, reducing the number of free parameters from $218\,760$ to $4\,626$.
The remaining dual Jacobi identities reduce this number to $4\,590$, and the planar cuts in Fig.~\ref{fig:cuts} leave $928$ free parameters.
After projecting the integrand onto an independent integral basis, we verified that all $928$ parameters cancel.
We verified all cuts in Fig.~\ref{fig:cuts} in $D$ dimensions by sewing tree amplitudes in ten-dimensional $\N=1$ SYM~\cite{Bern:2008ap}.
Moreover, within this 928-parameter solution space, the numerator of the last graph in Fig.~\ref{fig:two} can be set to zero.

The replacements $C_i\to\widetilde N_i$ and $g\to\kappa/2$ in Eq.~\eqref{eq:amp} give the two-loop six-point $\N=8$ SUGRA integrand,
\begin{equation}
    \M_6^{(2)}=-\left(\frac{\kappa}{2}\right)^8\sum_{\sigma\in S_6}\sum_{i=1}^{23}
    \int\!\prod_{r=1}^2\frac{\dd^D\ell_r}{(2\pi)^D}\,
    \frac{1}{S_i} \frac{N_i\widetilde N_i}{\prod_{\alpha_i} P_{\alpha_i}^{\,2}}\,,
    \label{eq:double}
\end{equation}
where $\widetilde N_i$ denotes the CK-dual numerator of a second $\N=4$ SYM copy with independent supermomentum $\widetilde Q=\left.Q\right|_{\eta_j^A\to\eta_j^{A+4}}$ for $A=1,\ldots,4$.

For both the one- and two-loop CK-dual integrands, the complete data for the master numerators, color factors, symmetry factors, propagators, and dual Jacobi relations are provided in the ancillary files. At two loops, we provide a solution with all 928 free parameters set to zero.

\section*{Ultraviolet structure}
Using the two-loop SYM and SUGRA integrands we extract their UV poles at the critical dimension, which probe the six-point counterterms and test our results against string theory.

\begin{figure}[!t]
    \centering\resizebox{0.5\linewidth}{!}{\begin{tikzpicture}[line cap=round]
  \def\vacradius{.72cm}
  \foreach \shiftx/\arcangles/\vname in {0/{72,108,252,288}/\VP,2.85/{90,270}/\VNP}{
    \begin{scope}[xshift=\shiftx cm]
      \draw[prop] (0,0) circle[radius=\vacradius];
      \draw[prop] (-\vacradius,0) -- (\vacradius,0);
      \foreach \angle in \arcangles
        \fill[accent] (\angle:\vacradius) circle[radius=1.9pt];
      \ifdim\shiftx cm>0pt
        \fill[accent] (-.22,0) circle[radius=1.9pt] (.22,0) circle[radius=1.9pt];
      \fi
      \node[anchor=north,inner sep=0pt] at (0,-.86) {$\vname$};
    \end{scope}
  }
\end{tikzpicture}}
    \caption{Planar $\VP$ and nonplanar $\VNP$ vacuum integrals at $D_c=7$. Each blue dot raises the propagator power by one.}
    \label{fig:vac}
\end{figure}
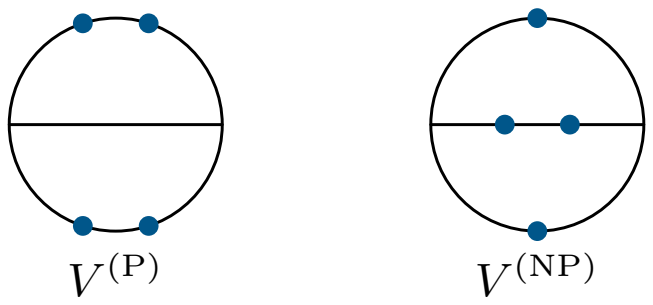

As at four and five points~\cite{Bern:1998ug,Carrasco:2011mn}, both amplitudes first diverge logarithmically at $D_c=7$, with no UV subdivergences since each subloop has degree at most $D-8$. To retain the leading terms at large loop momenta, we drop external momenta from loop propagators but keep them in tree propagators and numerators~\cite{Carrasco:2011mn,Bern:2012uf}. We reduce tensor integrals by Lorentz invariance and use an auxiliary mass to separate UV and infrared poles~\cite{Vladimirov:1979zm,Chetyrkin:1984xa}. In $D=7-2\varepsilon$, all terms reduce to the planar and nonplanar vacuum integrals in Fig.~\ref{fig:vac}, with UV poles~\cite{Carrasco:2011mn}
\begin{equation}
    \VP=-\frac{\pi}{20(4\pi)^7\varepsilon}\,,
    \qquad \VNP=-\frac{\pi}{30(4\pi)^7\varepsilon}\,.
    \label{eq:vac}
\end{equation}

\subsection*{UV divergence in SYM}
In $\N=4$ SYM, nine of the 23 graphs in Fig.~\ref{fig:two} contribute to the UV pole: each has two tree propagators and a loop-independent numerator, with four reducing to $\VP$ and five to $\VNP$. 
Writing $\Tr_{i_1\ldots i_n}=\mathrm{tr}(T^{a_{i_1}}\cdots T^{a_{i_n}})$ with $\mathrm{tr}(T^a T^b)=\delta^{ab}$, we obtain for four-dimensional MHV external states
\begin{align}
    \A_6^{(2)}\big|_{\rm UV}
    &=\frac{g^8}{16}\Bigl\{V_{\rm ST}\bigl[\Tr_{123456}\,\mathrm{UV}(123456)+\mathrm{perms}\bigr]\notag\\
    &\quad{}+V_{\rm DT}\bigl[\Tr_{12}\Tr_{3456}\,\mathrm{UV}(12;3456)\notag\\
    &\quad{}+\Tr_{123}\Tr_{456}\,\mathrm{UV}(123;456)+\mathrm{perms}\bigr]\Bigr\}\,,
    \label{eq:sympole}
\end{align}
where the permutations sum over the 120 inequivalent cyclic single traces in the first line, and over the 90 and 40 inequivalent double traces of the forms $\Tr_{12}\Tr_{3456}$ and $\Tr_{123}\Tr_{456}$, respectively.
The vacuum-integral factors $V_{\rm ST}$ and $V_{\rm DT}$ are given by
\begin{equation}
    \begin{aligned}
        V_{\rm ST}&=N_c^2\VP+12(\VP+\VNP)\,,\\
        V_{\rm DT}&=-12N_c(\VP+\VNP)\,,
    \end{aligned}
    \label{eq:vstdt}
\end{equation}
matching the four- and five-point two-loop pattern~\cite{Bern:2010tq,Carrasco:2011mn}. 
There is no triple-trace pole. This is because the $D_c=7$ counterterms are of the form $D^2 F^4$, whereas a triple-trace local operator requires at least $(\Tr F^2)^3\sim F^6$ (since $\Tr F=0$) and thus has higher dimension.

As at five points~\cite{Carrasco:2011mn}, we antisymmetrize $\beta$ in legs $2$ and $3$ and define the mixed Gram determinant for ordered quadruples $I=(i_1,\ldots,i_4)$ and $J=(j_1,\ldots,j_4)$:
\begin{equation}
    \begin{gathered}
        \gamma_{123456}=\beta_{123456}-\beta_{132456}\,,\\
        G_{I|J}=\det(p_{i_a}\cdot p_{j_b})=-\epsilon_I\epsilon_J\,,
    \end{gathered}
    \label{eq:gammagram}
\end{equation}
with $G_I\equiv G_{I|I}$. In terms of $\beta$ and $\gamma$, the single- and double-trace kinematic coefficients in Eq.~\eqref{eq:sympole} are
\begin{align}
    &\mathrm{UV}(123456)=-\frac{1}{2}\sum_{\mathbb{Z}_6}
    \frac{G_{1234|4561}}{s_{23}s_{34}s_{45}s_{56}s_{61}}\notag\\
    &\quad\times\Bigl[s_{234}(S_3-s_{45})\,\beta_{123456}
    -s_{34}(S_3+2s_{23})\,\gamma_{123456}\Bigr]\,,\notag\\
    &\mathrm{UV}(12;3456)=-\frac{s_{12}\,G_{6123|3456}}{s_{34}s_{45}s_{56}s_{63}}\,\gamma_{612345}\,,
    \label{eq:symbeta}\\
    &\mathrm{UV}(123;456)=-\frac{s_{123}^3\bigl[G_{1234|4561}\,\beta_{123456}-(4\leftrightarrow 6)\bigr]}
    {s_{12}s_{23}s_{31}s_{45}s_{56}s_{64}}\,,\notag
\end{align}
where $s_{ijk}=(p_i+p_j+p_k)^2$, $S_3=s_{123}+s_{234}+s_{345}$. In each term of Eq.~\eqref{eq:symbeta}, the mixed Gram determinant cancels the two Levi-Civita denominators inside $\beta$ or $\gamma$, leaving only simple holomorphic collinear poles.

Comparing against the open-string disk amplitude at order $\alpha'^3$~\cite{Schlotterer:2012ny,Broedel:2013aza}, we find exact agreement for the single-trace term, while the double-trace terms reduce to compact Parke--Taylor forms:
\begin{equation}
    \begin{aligned}
        \mathrm{UV}(123456)&=(M_3 \vec A)_{123456}\,,\\
        \mathrm{UV}(12;3456)&=\frac{\delta^{(8)}(Q)\,s_{12}^3}{\PT_{12}\PT_{3456}}\,,\\
        \mathrm{UV}(123;456)&=\frac{\delta^{(8)}(Q)\,s_{123}^3}{\PT_{123}\PT_{456}}\,,
    \end{aligned}
    \label{eq:symstr}
\end{equation}
where $\vec A$ is the six-vector of color-ordered SYM MHV tree amplitudes $A^{(0)}(1,\pi,5,6)=\delta^{(8)}(Q)/\PT_{1\pi 56}$ with $\pi\in S_3(\{2,3,4\})$, $M_3$ is the $\zeta_3\alpha'^3$ coefficient of the open-string disk matrix~\cite{Schlotterer:2012ny,Broedel:2013aza}, and $(M_3 \vec A)_{123456}$ denotes its entry corresponding to the ordering $(123456)$. We also verified that the six-field matrix elements of the $D^2 F^4$ counterterms reproduce Eq.~\eqref{eq:symstr}: the single-trace part agrees with the $\alpha'^3$ effective operator~\cite{Koerber:2001uu,Barreiro:2012aw}, while the double-trace part is reproduced by $t_8\,\partial_\rho\Tr(F^2)\,\partial^\rho\Tr(F^2)$~\cite{Berkovits:2009aw,Bossard:2010pk}.
\subsection*{UV divergence in SUGRA}
In $\N=8$ supergravity, all but the last graph in Fig.~\ref{fig:two} can contribute to the UV pole.
In terms of $\gamma$ and $G_{I|J}$ defined in Eq.~\eqref{eq:gammagram}, the two-loop six-graviton UV pole takes the compact form
\begin{gather}
    \M_6^{(2)}\big|_{\rm UV}
    =\left(\frac{\kappa}{2}\right)^8(\VP+\VNP)\sum_{\sigma\in S_6}\mathcal U_\sigma\,,
    \label{eq:pole}\\
    \begin{aligned}
        &\mathcal U_{123456}=\tfrac12\,\gamma_{123456}\widetilde\gamma_{124365}
        \frac{G_{1234}G_{1456|1356}\,P_{123456}}
        {s_{13}s_{15}s_{16}s_{23}s_{36}s_{56}}\,,\\
        &P_{123456}=2s_{145}(s_{14}+3s_{13})\\
        &\hphantom{P_{123456}={}}{}+s_{15}(s_{16}-s_{45}-2s_{134}-5s_{46})\,,
    \end{aligned}\notag
\end{gather}
where $\widetilde{\gamma}=\left.\gamma\right|_{\eta_j^A\to\eta_j^{A+4}}$.
As in SYM, the two Gram determinants in each term cancel all four Levi-Civita denominators inside $\gamma_{123456}\widetilde\gamma_{124365}$, leaving only simple holomorphic collinear poles~\cite{Bern:1998sv}. 

Comparing against the closed-string tree amplitude at order $\alpha'^5$~\cite{Schlotterer:2012ny,Mafra:2015mja}, we find the prediction
\begin{equation}
    \begin{aligned}
        \left.\M_6^{(2)}\right|_{\rm UV}^{\rm string}
        &=-4\left(\frac{\kappa}{2}\right)^8(\VP+\VNP)\, A_L^{\mathsf T} S_0 M_5 \tilde A_R\\
        &=\left(\frac{\kappa}{2}\right)^8\frac{\pi}{3(4\pi)^7\varepsilon}\, A_L^{\mathsf T} S_0 M_5 \tilde A_R\, .
    \end{aligned}
    \label{eq:string}
\end{equation}
Here $A_L$ and $\tilde A_R$ are six-vectors of color-ordered SYM trees with entries $A^{(0)}(1,\sigma,6,5)$ and $\tilde A^{(0)}(1,\sigma,5,6)$, where $\sigma$ permutes $\{2,3,4\}$. Here $S_0$ is the KLT kernel~\cite{Kawai:1985xq} and $M_5$ is the $\zeta_5\alpha'^5$ coefficient of the open-string disk matrix~\cite{Broedel:2013aza}. Using two KLT bases, we verified analytically that Eqs.~\eqref{eq:pole} and~\eqref{eq:string} agree for four-dimensional MHV states.

\section{Summary and discussion}
\label{sec:summary}

We have constructed global off-shell CK-dual full-color integrands for the six-point MHV amplitude in $\N=4$ SYM at one and two loops, obtained the corresponding two-loop $\N=8$ SUGRA integrand via the double copy, and verified that their UV poles in $D=7-2\varepsilon$ match open- and closed-string predictions for four-dimensional MHV states.
The essential ingredient is the prefactor $\beta$ in Eq.~\eqref{eq:intro-betas}, which isolates the external helicity dependence in two Levi-Civita denominators so that all loop dependence is polynomial in Lorentz scalar products, obeys minimal $\N=4$ power counting, and is fixed by four-dimensional planar cuts alone.

In the planar representation of Bern et al.~\cite{Bern:2008ap}, the numerators are local but contain explicit $\mu$ terms, $\mu_{ij}=\ell_i^{[4]}\cdot\ell_j^{[4]}-\ell_i\cdot\ell_j$ with $\ell_i^{[4]}$ the four-dimensional part of $\ell_i$, which vanish on four-dimensional cuts and had to be fixed by $D$-dimensional cuts. 
Our numerators avoid explicit $\mu$ terms at the cost of introducing nonlocal Levi-Civita denominators. The two forms are related by expanding $\ell_i^{[4]}$ in four independent external momenta,
\begin{equation}
    \mu_{ij}=\sum_{m,n=1}^4(\ell_i\cdot p_m)\,(G^{-1})_{mn}\,(\ell_j\cdot p_n)
    -\ell_i\cdot\ell_j\,,
    \label{eq:mu}
\end{equation}
where the Gram matrix $G_{mn}=p_m\cdot p_n$ has determinant $G_{1234}=-\epsilon_{1234}^2$. The parity-even part of our planar integrand reproduces the earlier result~\cite{Bern:2008ap}, including its $\mu$ terms. This suggests that our full-color solution can likewise be recast in a local form with explicit $\mu$ terms.

Feynman-diagram numerators with explicit polarization vectors are also local and free of $\mu$ terms, suggesting a heuristic origin of the $\beta$ prefactors. For four-dimensional external momenta and polarization vectors $e_i$, Cramer's rule gives
\begin{equation}
    e_i\cdot\ell=\frac{1}{\epsilon_{1234}}\sum_{m=1}^4
    \Big[\epsilon_{1234}\big|_{p_m\to e_i} \Big]\,(p_m\cdot\ell)\,,
    \label{eq:pol}
\end{equation}
so each polarization vector contracted with a loop momentum is traded for scalar products $p_a\cdot\ell$ at the cost of one Levi-Civita denominator. 
By supersymmetry, the six-point MHV superamplitude can be extracted from the component $A(1_{\phi^{12}},2_{\phi^{34}},3_{\phi^{12}},4_{\phi^{34}},5^+,6^+)$ with only two external gluons, in line with the two denominators of $\beta$. The analogous five-point component has one gluon and a single Levi-Civita denominator in the five-point prefactors~\cite{Carrasco:2011mn,Cai:2026cay}.
For $n$-point MHV amplitudes, this counting suggests $n-4$ Levi-Civita denominators.

The remarkable point is that such an ansatz---free of explicit $\mu$ terms but with nonlocal Levi-Civita denominators---admits global off-shell CK-dual solutions for $A_5$ up to three loops and $A_6$ up to two loops.
We have also found a one-loop representation for $A_7$ with three Levi-Civita denominators. We leave the details to future work.

Recently, the symbols of the full-color two-loop
six-gluon hard functions in $\N=4$ SYM were obtained
via a bootstrap approach for both MHV and NMHV
sectors~\cite{Cao:2026sek}.
With the complete set of massless two-loop six-point
master integrals now available~\cite{Liu:2026bml},
it would be interesting to integrate our results
in $D=4-2\varepsilon$ to determine the MHV hard function
beyond the symbol and obtain the corresponding
$\N=8$ SUGRA amplitude.

{\it Acknowledgments.}
This work is supported by the National Natural Science Foundation of
China (Grants No.~12425504, 12447101, 12247103) and by the Chinese
Academy of Sciences (Grant No.~YSBR-101).
We also acknowledge the support of the HPC Cluster of ITP-CAS.
AI systems assisted with calculations, generating figures, checking and exporting data files and refining the manuscript. The authors take full responsibility for the content.

\end{document}